\RequirePackage[T1]{fontenc}
\documentclass[journal]{IEEEtran}
\usepackage{cite,amsmath,amssymb,graphicx,booktabs,array}
\usepackage[hyphens]{url}

\newcommand{\NA}{\textemdash}

\begin{document}
\raggedbottom
\title{Digital Watermarking vs. Image Fingerprinting for Game-Asset Identification: Exact-Version and Family Retrieval}
\author{Aditya Teja Bhimavarapu\thanks{Independent Researcher. E-mail: adityatejabh@gmail.com.}}
\markboth{Research Manuscript}{Bhimavarapu: Watermarking vs. Fingerprinting for Game Assets}
\maketitle
\begin{abstract}
We compare four watermarks and six fingerprints for identifying versions and source families among 651 game-asset families (5,859 versions), three resolutions, nine exports, up to eight siblings and 10,000 archive images. Paired controls separate embedding from decoding. At 128-pixel WebP 75, PDQ and self-supervised copy detection (SSCD) recover 230/240 and 205/240 withheld families but 0/240 exact versions under joint 1\% selective-error calibration; the foreground descriptor recovers 158/240 versions. In other exports, the Prototype hybrid resolves 4/8 literal sibling collisions after eight-color quantization versus 0/8 for plain matching, and Watermark Anything (WAM) raises recovery from 61/240 to 179/240 after crop and from 88/240 to 195/240 after atlas resizing. Across 108 watermark, resolution and export cells, decoding at a fixed visual cutoff adds correct answers without losing one. In the primary WebP contrast, the Prototype hybrid recovers 153/240 versus 158/240 for its plain fingerprint (-2.1 percentage points; paired 95\% interval -7.9 to +3.3), below the five-point practical-gain criterion. Selective marking does not beat equal-budget random marking in primary confirmation utility, although its mean foreground color change is lower than in every random allocation at both budgets. These results identify export-specific benefits and limits; empirical calibration does not guarantee population error rates.
\end{abstract}

\section{Introduction}
A strategy game may use several versions of the same tower: faction recolors, equipment variants, or animation frames. After an export removes metadata and compresses the image, identifying the tower's source family is useful but insufficient to identify the version actually used. The two tasks can favor different representations. A fingerprint that deliberately tolerates color changes may retrieve the right family while confusing two registered versions. An embedded identifier can distinguish those versions only if its signal survives the export and the decoder associates it with the correct registry entry.

This creates a practical question: when does changing a sprite's pixels to carry an identifier improve identification enough to justify the change? Small transparent sprites provide an unusually demanding setting. Their useful signal occupies only part of the image, flat palettes make small color changes consequential, and resizing or palette reduction may remove distinctions that exist in the source. Measuring bit recovery alone does not answer the deployment question. Neither does comparing a conservative hybrid against a fingerprint that answers almost every query.

The published StrategAI framework motivates this setting through generated game assets and records of their creation~\cite{strategai}. The present study addresses detached-asset identification, not the framework's policy engine or generation quality. An earlier 80-sprite development study found that adding a fingerprint could rescue a weak payload decoder, while adding that decoder to the fingerprint offered no improvement in its primary compression condition. That observation motivates a broader comparison; it is not independent evidence for the new study's conclusions.

We compare four watermark methods with six fingerprints, including released copy-detection descriptors, on real sprites and two generated collections. We keep exact-version identification separate from source-family retrieval. Every watermark is evaluated with controls that distinguish the effect of embedding pixels from the effect of reading the embedded message. Unknown-source thresholds are calibrated separately from the measurement of wrong-version errors, and comparisons retain coverage as well as accuracy.

A second question is whether a project should mark every active asset. We test a simple enrollment-based policy that predicts the benefit of marking a family and allocates a fixed marking budget. Its predictions use only unmarked enrollment features at deployment. The evaluation rebuilds the resulting mixed gallery and compares it with random marking at the same budget. Never marking is an explicit comparator, and a secondary positive-gain rule may select no families. A benefit is an empirical result to establish, not a premise of the method.

The contributions are: (1) an auditable game-asset benchmark with explicit version and family labels, real and generated sources, and independent variation of sibling and distractor counts; (2) paired controls for watermark-induced fingerprint drift, decoder contribution, unknown associations and wrong-version risk, revealing distinct compression, palette and resampling regimes; and (3) a held-out evaluation of family-level selective marking, including image-quality and operational costs. We do not propose a new watermark or fingerprint backbone.

\section{Related Work}
\subsection{Watermarking and Content Identification}
TrustMark embeds and recovers messages across image resolutions~\cite{trustmark_paper}. Watermark Anything (WAM) predicts localized watermark regions and messages~\cite{wam}; Pixel Seal studies robust image and video watermarking with perceptual attenuation~\cite{pixelseal}. These continuous-tone models motivate testing released weights on transparent sprites, while work on reversible hiding in palette images illustrates a different, discrete-color design space~\cite{wu2017palette}. None of those published operating points specifies the alpha-preserving wrapper and small export sizes tested here.

The DISC21 challenge established a million-image reference collection for copy detection~\cite{disc21}. SSCD learns a descriptor for that setting~\cite{sscd}, and the released ISC21 descriptor comes from a leading competition system~\cite{isc21}. DINOv2 supplies general visual features~\cite{dinov2}. PDQ and the foreground DCT descriptor belong to the broader perceptual-hashing tradition~\cite{zauner2010,farid2021,pdq}; the International Standard Content Code specifies another content-derived identifier framework~\cite{iscc_iso}. Invariance useful for retrieving a modified copy may obscure which recolor or frame was registered. We therefore measure exact version and source family separately.

C2PA describes watermarks and fingerprints as soft bindings that can help resolve a manifest after hard bindings are lost~\cite{c2pa_spec}. A soft match alone does not authenticate image bytes. The general-media benchmark of Kazempourradi, Mojtahedi and Mohseni already compares watermark and fingerprint soft bindings, including false matches and embedding-induced fingerprint drift~\cite{softbenchmark}. Our contribution is the game-asset identity hierarchy, export regimes and family-level marking decision, not the first comparison of the two technologies. Open-set identification evaluations also separate mated retrieval from non-mated false identification and report behavior as gallery size and threshold change~\cite{iso19795,nist_frvt_id}. Our unknown controls, withheld siblings and registered versions make those error sources visible without asserting biometric-standard compliance.

\subsection{Abstention and Asset Selection}
Selective prediction trades coverage against error~\cite{selective,selectivenet}. Recent evaluations show why a fixed working point or a single area-under-curve summary can mislead when systems have different scores and error costs~\cite{jaeger2023,feng2023,traub2024}. Accordingly, we report the calibrated operating points, preserve tied confidence groups and compare errors at exactly common attainable coverage. Unknown-source rejection is calibrated separately from distinguishing a near sibling.

Within-image adaptive watermarking chooses where or how strongly to modify each image. Our policy instead chooses which registered families receive an existing mark. Its simple ridge model and budgeted ranking are evaluated against equal-budget random allocations. We claim measured behavior under this protocol, not a novel regression method or proof of priority for asset selection.

\section{Identification Tasks and Decision Rules}
\subsection{Version, Family and Unknown Queries}
Let $\mathcal{R}=\{(z_i,f_i,I_i)\}$ be a gallery containing version identifiers $z_i$, family identifiers $f_i$ and enrolled images $I_i$. A query $q$ is an exported asset. Exact-version identification returns an enrolled $z_i$ or abstains. Family retrieval returns $f_i$ or abstains. A registered query has a correct version and family. A withheld sibling has a correct family but no correct enrolled version. An unknown-source query has neither.

A family association for a withheld sibling is therefore a success only in the family task. In the version task it is a nonmember acceptance. Likewise, an exact pixel collision between two registered versions creates an identity ambiguity; we retain it and report its stratum rather than breaking the tie using the ground truth. Identification does not authenticate the submitted bytes or establish ownership. Applications requiring integrity still need their ordinary authenticated-record checks independently of a soft association.

\subsection{Fingerprint and Payload Retrieval}
For a fingerprint distance $d(q,I_i)$, the version rule accepts the unique nearest candidate if its distance is at most a calibrated threshold. Nearest distances within $10^{-6}$ are treated as ties. Family retrieval first minimizes distance within each family, then applies the same uniqueness rule between families. A query with no sufficiently opaque support abstains and remains in the denominator.

The original lightweight fingerprint combines a 64-bit foreground DCT hash and a 128-dimensional luminance/color vector. Its ranking distance is
\begin{equation}
 d_{\mathrm{orig}}(q,I)=\max\left\{\frac{H(q,I)}{12},\frac{\operatorname{RMS}(q,I)}{0.08}\right\},
\end{equation}
with an eligibility cutoff no greater than one. This preserves both components but recalibrates the ranking; it is not the earlier frozen singleton rule. PDQ uses fractional Hamming distance. The neural descriptors use cosine distance, and the color-sensitive baseline uses Euclidean distance over spatial RGB values and foreground HSV histograms. Appendix~\ref{app:descriptors} specifies both local descriptors. We evaluate released descriptor embeddings, without reproducing complete competition-specific whitening or background-normalization pipelines.

Each watermark assigns an expected binary codeword to a registered identifier. Retrieval ranks registered codewords by fractional Hamming distance from the decoded word, with calibrated acceptance and tie rejection. This common codeword-retrieval adapter is distinct from each vendor's complete blind-detection or error-correction API. Codeword collisions are audited. A high fraction of correct bits is not counted as a correct identification unless the selected identifier is correct.

The hybrid first considers a unique eligible payload candidate. It accepts that candidate only if the candidate also passes the fingerprint distance cutoff. Otherwise, it falls back to the fingerprint decision. The decoder-disabled control uses exactly the hybrid's fingerprint cutoff, allowing the incremental contribution of message reading to be measured on the same pixels and references.

\subsection{Paired Deployment Controls}
\begin{table}[!t]
\centering
\caption{Controls separate pixel changes from message reading. Active references vary as shown; archive distractors remain unmarked.}
\label{tab:arms}
\setlength{\tabcolsep}{3pt}
\begin{tabular}{@{}>{\raggedright\arraybackslash}p{.19\columnwidth}>{\raggedright\arraybackslash}p{.18\columnwidth}>{\raggedright\arraybackslash}p{.22\columnwidth}>{\raggedright\arraybackslash}p{.31\columnwidth}@{}}
\toprule
Control & Query & Active reference & Decision\\\midrule
Plain & Plain & Plain & Fingerprint\\
Drift & Marked & Plain & Fingerprint\\
Marked index & Marked & Marked & Fingerprint\\
Payload only & Marked & Codeword & Codeword lookup\\
Hybrid & Marked & Marked & Both routes\\
Hybrid, off & Marked & Marked & Same cutoff, no decoding\\\bottomrule
\end{tabular}
\end{table}
Table~\ref{tab:arms} specifies the controls. Plain versus hybrid measures the net deployment change. Drift tests compatibility with an existing unmarked index. Marked-index lookup can benefit from distinctions introduced by embedding even without reading the message. Before the additional confidence-margin calibration, comparing the hybrid with its decoder-disabled control isolates message reading under identical visual eligibility.

The gallery models marked active assets coexisting with an unmarked archive. Archive entries have reserved candidate codewords, so the payload search includes the same registered identifier population as fingerprint search, although those archive images were not physically embedded. We measure embedding costs for active versions only. The study is not an evaluation of a fully watermarked archive or a deployment that removes never-emitted archive codewords from lookup.

\section{Data and Experimental Protocol}
\subsection{Sources, Versions and Splits}
\begin{figure*}[!t]\centering\includegraphics[width=\textwidth]{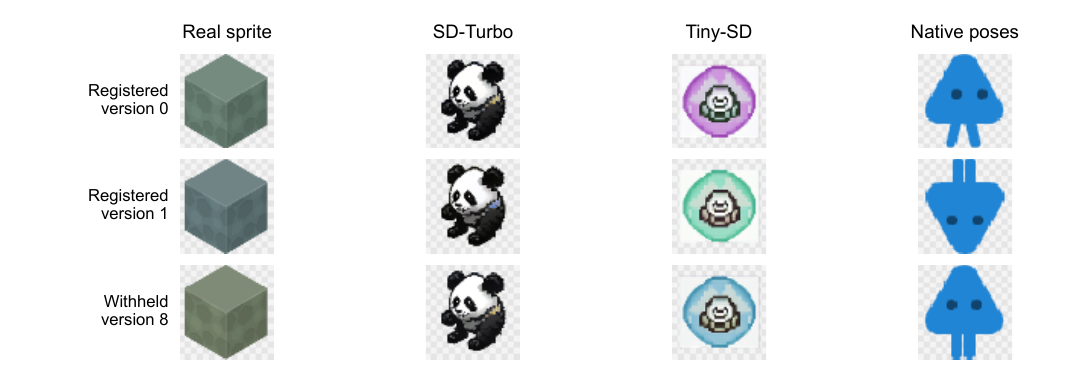}\caption{Deterministically chosen development examples from the first family in each source stratum. The anchor and a registered sibling appear above a withheld sibling. Checkerboards indicate transparency. These examples illustrate the labels and are not selected by retrieval performance.}\label{fig:examples}\end{figure*}
\begin{table}[!t]
\centering\caption{Family and unknown-control counts. Related sources remain within a split. Native characters are an additional stratum.}\label{tab:data}
\setlength{\tabcolsep}{4pt}
\begin{tabular}{@{}lrrrr@{}}\toprule
Collection & Dev. & Cal. & Test & Confirm.\\\midrule
Kenney source families & 10 & 40 & 80 & 80\\
SD-Turbo families & 10 & 40 & 80 & 80\\
Tiny-SD families & 10 & 40 & 80 & 80\\
Native characters & 1 & 5 & 6 & 9\\
Unknown controls & 1,144 & 1,018 & 410 & 517\\\bottomrule
\end{tabular}
\end{table}
The main collection contains 210 real-sprite families and 210 families from each of SD-Turbo and Tiny-SD (Table~\ref{tab:data}). Real sprites come from a recorded mirror of Kenney's CC0 assets~\cite{kenney}. The generated images are new experimental fixtures, not recovered assets from the published StrategAI implementation. SD-Turbo uses one inference step at native resolution 256; Tiny-SD uses 25 steps, guidance 7.5 and native resolution 512~\cite{sdturbo,tinysd}. Both use fixed object prompts and seeds. The two generators share subject labels and split membership. A fixed pretrained foreground procedure thresholds the mask, retains its largest connected component and fills internal holes.

Each main family has nine deterministically ordered versions: the base, two brightness changes and six hue changes. The ordering is permuted per family before selecting the query anchor (Fig.~\ref{fig:examples}). These controlled variants isolate version discrimination; they do not represent the full distribution of artist-authored edits. The additional native-character families contain pose or equipment variants, with recorded recolor padding when fewer than nine native variants are available. A pre-scoring label audit removed two unrelated tile folders and one duplicate character-color group. The preserved manifests record this correction.

All 651 retained families have nine versions. Four families had no pixels meeting the foreground-support threshold; their 36 versions remain in the study. The input audit found 28 within-family pixel-collision groups and no pixel-identical collisions across families or splits before export. Source packs and related pack extensions stay in one split, as do generated subjects. The real test and confirmation groups each draw from 17 packs. The native strata each share one pack and support limited independent inference.

Versions $0$ through $K-1$ are enrolled for $K\in\{1,2,4,8\}$. Version 0 supplies registered queries, while version 8 supplies withheld-family queries. All prepared families can appear as enrolled references; split restrictions govern query-based fitting and evaluation. Each condition adds $D\in\{100,1000,10000\}$ distinct archive sprites from packs separate from the active families. Each archive entry is treated as a single-entry family; archive entries need not be unrelated to one another. Thus total gallery size is $651K+D$, reaching 15,208 entries. $D$ is not the total registry size.

\subsection{Exports and Model Adaptation}
We evaluate 64-, 128- and 256-pixel outputs. Real and native sprites use nearest-neighbor resizing; generated assets use Lanczos. Marking occurs at the chosen output size, before the queried export. The nine exports are PNG, WebP qualities 90/75/60, 256- and 8-color median-cut palettes, a nominal 5\% border crop resized back to the original dimensions, a 75\% atlas-size down/up round trip, and an 8-bit premultiplied-alpha round trip. The executable recipes specify rounding, color conversion and resampling.

The four watermark methods are the earlier foreground prototype, TrustMark-Q, WAM with released SA-1B weights, and Pixel Seal. The fingerprints are the original foreground descriptor, a color-sensitive spatial/histogram baseline, PDQ, SSCD, ISC21 and DINOv2-S/14. Exact normalized-RGBA matching is a separate control. All pretrained models are used without retraining.

The neural descriptor outputs have 512 dimensions for SSCD's released \texttt{disc\_mixup} model, 256 for ISC21's \texttt{v107} model and 384 for DINOv2-S/14. Sprite resolution is measured before method-specific input resizing: our SSCD and DINOv2 wrappers use 288- and 224-pixel square inputs, respectively, while ISC21 retains its released preprocessor. The registered codewords have 63 bits for the prototype, 100 for TrustMark-Q, 32 for WAM and 256 for Pixel Seal. These lengths include each adapter's coding representation and are not equal uncoded payload capacities.

Neural RGB methods receive sprites composited on neutral gray. The neural watermark adapter copies encoded RGB only into fully opaque pixels and preserves alpha and translucent pixels. The prototype retains its own original foreground eligibility and embedding rule. Its foreground DCT implementation requires at least 1,024 pixels with alpha $\geq240$ and 16 eligible $8\times8$ blocks (each at least 90\% opaque). It encodes a 32-bit identifier as a 63-bit shortened BCH transport word, then modulates four mid-frequency DCT coefficient pairs per block with target gap $\Delta_q=8$ and quantized CIEDE2000 backtracking capped at 2.5. Extraction majority-votes repeated bit positions; the benchmark retrieves the nearest registered codeword by fractional Hamming distance rather than invoking standalone BCH correction. The complete rule is in Appendix~\ref{app:prototype}. Development-only checks compare the neural adaptation with full-RGB encoding. We report small-resolution failures rather than modifying the models after observing test outcomes. Released model and code hashes, preprocessing details and package versions are retained. Code licenses and training-data conditions are recorded separately; a permissive code license alone does not establish unrestricted use of every associated artifact.

\subsection{Unknown Calibration and Risk}
Each unknown control receives one deterministically assigned export from the nine-operation mixture, repeated at the three resolutions. This avoids presenting nine transformations of the same unknown as nine independent controls. Thresholds use only the 1,018 calibration unknowns, separately for size, gallery condition, task and method. The primary target is an empirical 1\% calibration acceptance rate. The cutoff admits at most $\lfloor0.01n\rfloor$ controls; tied cutoff scores are excluded together. Hybrid routes receive half the budget each. An exploratory 0.3\% operating point is reported without claiming a corresponding population guarantee.

The primary operating points additionally calibrate an abstention margin on the calibration families from the three main strata. At each resolution and gallery condition, we choose the largest complete confidence prefix whose empirical selective error is at most 1\%, pooling member and withheld exports. Version and family tasks calibrate separately; no qualifying prefix means full abstention. This margin can only remove acceptances from the unknown-calibrated rule. It is not a finite-sample risk guarantee, particularly because edits share families. Unknown-only operating points remain secondary results. This addition was prospectively recorded in a protocol amendment before any test scoring.

The unknown test and confirmation controls occupy only five packs each. Accordingly, the number of files overstates independent source diversity. We report accepted counts, pack-based resampling and descriptive binomial intervals clearly labeled as ignoring pack dependence. Zero observed errors do not certify a production false-association rate. These unknowns are real sprites; their error rates do not establish behavior on independently generated unknown families.

For registered queries, we report correct versions, wrong siblings, wrong families and abstentions. Withheld queries report nonmember acceptance and family recovery separately. Coverage is the fraction accepted; selective risk is the fraction wrong among accepted answers and is undefined at zero coverage. Risk--coverage curves increase a nearest-versus-runner-up margin requirement at fixed unknown-calibrated cutoffs. Tied confidence groups remain intact, and comparisons identify common attainable coverage rather than treating different acceptance rates as equivalent.

\subsection{Primary Contrast and Uncertainty}
The primary cell is 128 pixels, WebP quality 75, $D=1000$ and $K=8$. Development results select the strongest plain descriptor first, then its strongest hybrid watermark. The primary contrast is their difference in exact-version correct rate, accompanied by wrong-version frequency, coverage and withheld-version acceptance. The predeclared practical criterion requires at least a five-percentage-point gain, a paired 95\% interval above zero, and no greater than a one-point increase in wrong-version frequency; unknown acceptance is reported alongside this criterion.

We use 2,000 fixed-seed paired cluster bootstrap samples. Real-art packs remain intact. Generated results are coupled by subject across the two generators. The main combined estimate weights real, SD-Turbo and Tiny-SD strata equally; native characters are reported separately. Repeated exports and versions are not independent samples. Other method rankings and factor comparisons are descriptive rather than a collection of uncorrected significance claims.

\section{Enrollment-Based Selective Marking}
The policy's training target is the development-family utility difference between the chosen hybrid and its plain fingerprint at their joint calibrated operating points. Correct versions receive utility $+1$, wrong accepted versions $-5$, and abstentions zero, averaging member and withheld queries equally across the nine exports. A withheld version accepted as a known version therefore incurs the error cost. This utility encodes an explicit error preference, not a universal valuation of attribution mistakes.

A standardized ridge regression with coefficient penalty one predicts that difference from unmarked enrollment information: nearest-sibling distance, nearest foreign-family distance, opaque fraction, RGB entropy, output size and a visual-collision indicator. It uses development families from the three main source strata (90 family-by-resolution rows across 30 families and three sizes). It does not use a confirmation query, an already embedded mark or its future decoding outcome as an input.

At each resolution, the policy selects the top 20\% or 50\% predicted gains, with exact rounded family budgets enforced within each enrollment split. We compare never marking, always marking, these two selections, 20 deterministic random selections at each matching budget, and a secondary positive-gain-only rule. All enrolled versions of a selected family are charged to its budget.

For every policy, selected families have marked references and other families retain plain references. Queries use the corresponding released pixels. Decoding also runs on unmarked queries, and unknown calibration and calibration-family margin selection are repeated against the actual mixed gallery. This step matters: combining per-query predictions from incompatible all-marked and all-plain galleries would not evaluate a deployable selective system. Note on execution separation: batch scoring wrote prediction arrays for all splits prior to fitting, while explicit development masks restricted every learned choice; an independent audit verified exact reconstruction of descriptor choice, watermark choice, targets, standardization and coefficients using development query labels only (zero confirmation query labels used).

\section{Results}
\begin{table*}[!t]
\centering
\caption{Primary test condition: 128 pixels, WebP 75, eight enrolled versions per family and 1,000 archive distractors (6,208 total references). Counts cover 240 main test families; unknown counts cover 410 controls from five packs. Joint calibrated operating points are shown. A withheld-family success is not an exact-version success.}
\label{tab:primary}
\setlength{\tabcolsep}{4pt}
\begin{tabular}{@{}lrrrrrrr@{}}\toprule
Method & Correct & Wrong & Coverage & Risk & Withheld & Family & Unknown\\
 & versions & versions & (\%) & (\%) & accepted & recovered & accepted\\\midrule
Exact pixels & 0/240 & 0/240 & 0.0 & \NA & 0/240 & 2/240 & 0/410\\
Original foreground & 158/240 & 0/240 & 65.8 & 0.0 & 0/240 & 192/240 & 0/410\\
Color-sensitive & 1/240 & 0/240 & 0.4 & 0.0 & 0/240 & 61/240 & 0/410\\
PDQ & 0/240 & 0/240 & 0.0 & \NA & 0/240 & 230/240 & 0/410\\
SSCD & 0/240 & 0/240 & 0.0 & \NA & 0/240 & 205/240 & 0/410\\
ISC21 & 0/240 & 0/240 & 0.0 & \NA & 0/240 & 160/240 & 0/410\\
DINOv2-S & 2/240 & 0/240 & 0.8 & 0.0 & 0/240 & 180/240 & 1/410\\
Prototype + Original foreground & 153/240 & 0/240 & 63.7 & 0.0 & 0/240 & 186/240 & 0/410\\
TrustMark-Q + Original foreground & 110/240 & 0/240 & 45.8 & 0.0 & 0/240 & 186/240 & 0/410\\
WAM + Original foreground & 154/240 & 1/240 & 64.6 & 0.6 & 2/240 & 188/240 & 0/410\\
Pixel Seal + Original foreground & 155/240 & 0/240 & 64.6 & 0.0 & 0/240 & 187/240 & 0/410\\
\bottomrule\end{tabular}
\end{table*}

\subsection{Primary Version and Family Results}

Development selection chose Original foreground as the plain descriptor and Prototype as its hybrid watermark. Table~\ref{tab:primary} reports every plain descriptor and the four hybrids using that selected descriptor. The primary correct-version difference was -2.1 percentage points (95\% paired cluster interval -7.9 to +3.3). The primary comparison did not meet the predeclared practical-gain criterion. This criterion combines an effect-size requirement with wrong-version frequency; failure to meet it is not evidence of equivalence.

The source-stratum correct-version counts were real: 39/80 plain and 41/80 hybrid, turbo: 61/80 plain and 58/80 hybrid, tiny: 58/80 plain and 54/80 hybrid, native: 6/6 plain and 6/6 hybrid. The six native test characters share one pack; their counts are additional evidence, not six independent packs.

The plain rule accepted 0/240 withheld versions, compared with 0/240 for the hybrid. In the separate family task, they recovered 192/240 and 186/240 withheld families. These denominators and labels make the distinction between family resemblance and exact registration explicit.

\subsection{Export Regimes and Decoder Contribution}

\begin{figure*}[!t]\centering\includegraphics[width=\textwidth]{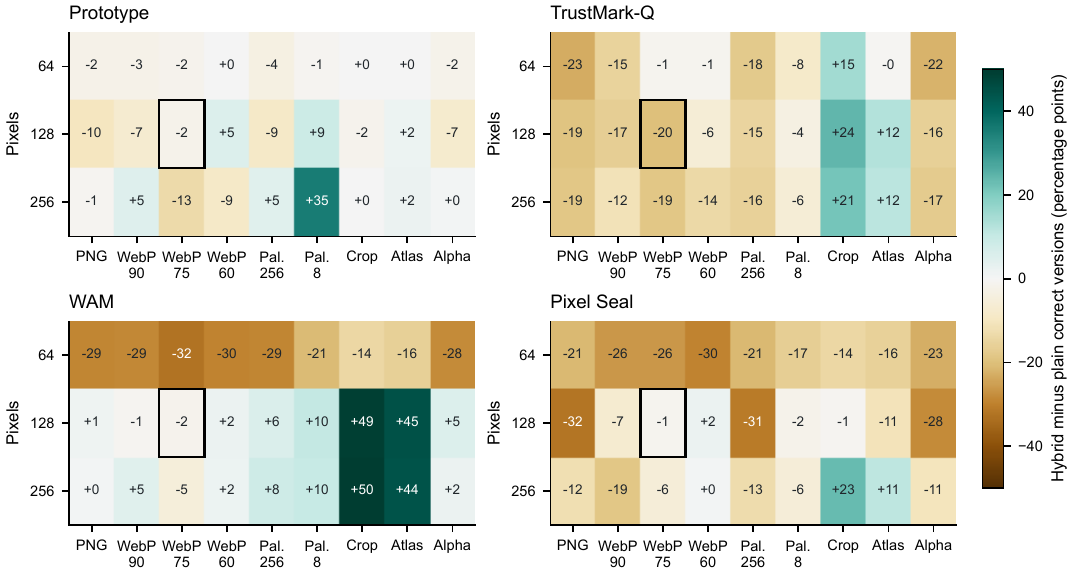}\caption{Change in correct-version rate from adding each watermark to the selected plain descriptor. Values are percentage points on the 240 main test families. Each panel uses the joint calibrated operating points; colors do not denote statistical significance.}\label{fig:regimes}\end{figure*}

Figure~\ref{fig:regimes} shows the full resolution/export grid for the selected descriptor and all four hybrids at the primary gallery composition. These are descriptive secondary conditions; the outlined cell is the primary contrast. The supplement retains every descriptor, gallery size, sibling count and operating point, including unknown-only calibration.

Before applying separately calibrated confidence margins, enabling the selected decoder on identical marked pixels and with the identical visual cutoff gained 0 correct registered answers and lost 0 in the primary cell. This fixed-rule comparison isolates message reading. Differences between independently calibrated joint operating points also reflect their learned abstention cutoffs.

\begin{figure*}[!t]\centering\includegraphics[width=\textwidth]{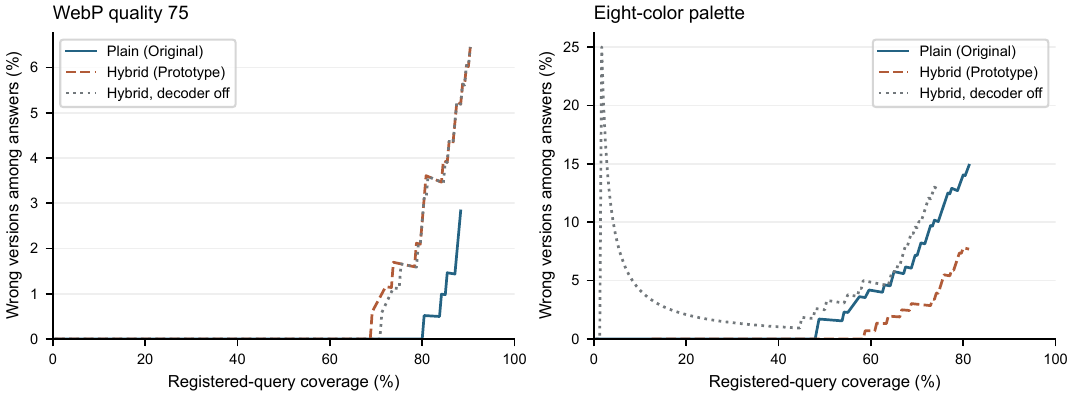}\caption{Registered-query risk--coverage curves at 128 pixels, $D=1000$ and $K=8$. Whole tied confidence groups are retained. The two export conditions were specified as ordinary compression and a palette stress condition; neither curve is used to choose a test-time operating point.}\label{fig:risk}\end{figure*}

Figure~\ref{fig:risk} varies only the confidence-margin requirement after unknown-distance calibration. It shows registered-query risk and coverage, not a production mixture of members and nonmembers. The decoder-disabled hybrid control shares the hybrid fingerprint cutoff. Differences between this control and the hybrid identify the contribution of message reading; comparisons with the unmarked fingerprint also include embedding and reindexing.

The candidate-codeword audit found Prototype: 0 duplicate groups among 15,208 entries, TrustMark-Q: 0 duplicate groups among 15,208 entries, WAM: 0 duplicate groups among 15,208 entries, Pixel Seal: 0 duplicate groups among 15,208 entries. This is a check of the assigned test identifiers, not a guarantee about arbitrary future registries.

For WebP 75, the largest exactly common attainable registered-query coverage was 88.3\% (212/240 answers each). At that descriptive point, the plain fingerprint made 6 wrong assignments and the hybrid 11. Complete tied confidence groups are retained; the comparison does not change the calibrated deployment rules.

For eight-color export, the largest exactly common attainable registered-query coverage was 81.2\% (195/240 answers each). At that descriptive point, the plain fingerprint made 29 wrong assignments and the hybrid 15. Complete tied confidence groups are retained; the comparison does not change the calibrated deployment rules.

For the selected hybrid's primary unknown-source rate, the pack-resampling interval was 0.00--0.00\%; the descriptive 95\% binomial interval was 0.00--0.90\%. The latter ignores pack dependence, and a degenerate pack interval cannot rule out errors in unseen packs. Corresponding intervals for every primary comparator and attainable coverage points are retained in the supplement.

\subsection{Selective Marking on Confirmation Families}

At the 20\% family budget, predicted-gain selection marked 132/651 enrolled families, including 50 confirmation families. Its confirmation utility differed from the mean of 20 equal-budget random allocations by -0.006 (95\% paired cluster interval -0.027 to +0.009). At the 50\% budget, the difference was +0.006 (-0.017 to +0.031).

\begin{figure*}[!t]\centering\includegraphics[width=\textwidth]{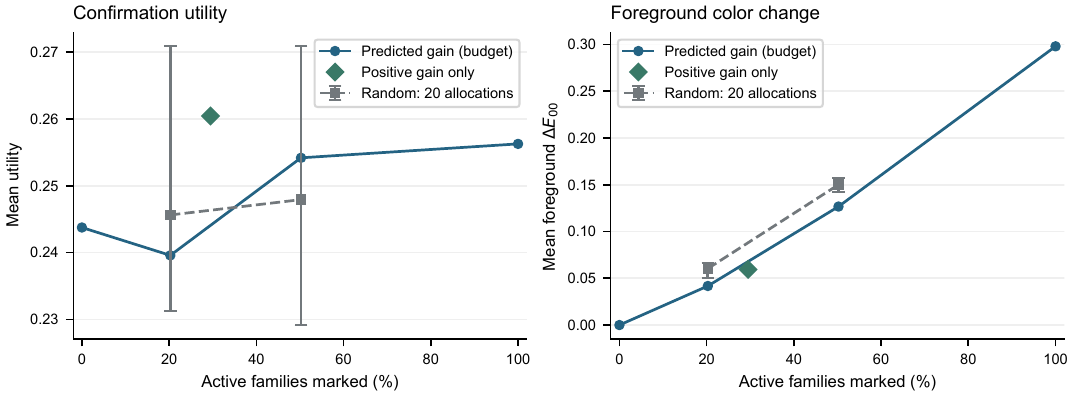}\caption{Selective marking at the primary confirmation condition. The registry is rebuilt and recalibrated for each allocation. Random bars show the range across 20 equal-budget allocations. Distortion averages foreground color change of the chosen watermark on selected main confirmation families and zero on unselected families; empty support has undefined quality.}\label{fig:selection}\end{figure*}

Figure~\ref{fig:selection} reports utility together with measured foreground color change. Random-allocation bars describe variation across the 20 fixed allocations; the paired cluster intervals above address source sampling. A marking fraction is a count budget, not a guarantee of proportional visual distortion. Both identification tasks and the additional budget rows appear in Table~\ref{tab:selective_full} and the supplement.

The realized confirmation unknown associations were never: 1/517, top20: 2/517, top50: 2/517, always: 2/517. Thus a nominally common calibration budget is accompanied by its observed held-out error counts, rather than treated as a guaranteed equal test error.

\subsection{Why Invariant Fingerprints Fail Version Identification}
\begin{table*}[!t]\centering
\caption{Unknown-only ($\alpha=1\%$) versus joint ($\alpha=1\%$, calibration-family risk $\leq 1\%$) operating points for all plain descriptors at 128 pixels, WebP 75, $D=1000$ and $K=8$ (240 main test families; 410 unknown controls). Color-invariant descriptors recover many withheld families yet trigger large sibling and withheld-version errors without margin calibration.}\label{tab:uonly}
\setlength{\tabcolsep}{4pt}\begin{tabular}{@{}lrrrrrrrrrr@{}}\toprule
 & \multicolumn{5}{c}{Unknown-only calibration (version)} & \multicolumn{3}{c}{Joint calibration (version)} & \multicolumn{2}{c}{Family (joint)}\\
\cmidrule(lr){2-6}\cmidrule(lr){7-9}\cmidrule(l){10-11}
Descriptor & Correct & Wrong sib. & Wrong fam. & Withheld acc. & Unk. & Correct & Wrong & Withheld acc. & Reg. & Withheld\\\midrule
Original fg. & 206 & 6 & 0 & 161 & 4 & 158 & 0 & 0 & 234 & 192\\
Color-sens. & 160 & 10 & 1 & 60 & 35 & 1 & 0 & 0 & 175 & 61\\
PDQ & 134 & 17 & 0 & 147 & 4 & 0 & 0 & 0 & 231 & 230\\
SSCD & 123 & 88 & 0 & 201 & 3 & 0 & 0 & 0 & 214 & 205\\
ISC21 & 105 & 63 & 0 & 156 & 2 & 0 & 0 & 0 & 174 & 160\\
DINOv2-S & 136 & 67 & 0 & 178 & 9 & 2 & 0 & 0 & 210 & 180\\
\bottomrule\end{tabular}\end{table*}

\begin{table}[!t]\centering
\caption{Source-stratum breakdown at 128 pixels, WebP 75, $D=1000$ and $K=8$ (joint calibration). Cells report exact-version / withheld-family correct counts. Native characters share one pack.}\label{tab:strata}
\setlength{\tabcolsep}{3.5pt}\begin{tabular}{@{}lrrrr@{}}\toprule
Descriptor & Real (80) & Turbo (80) & Tiny (80) & Native (6)\\\midrule
Original fg. & 39/54 & 61/67 & 58/71 & 6/0\\
Color-sens. & 1/18 & 0/23 & 0/20 & 0/1\\
PDQ & 0/71 & 0/80 & 0/79 & 0/0\\
SSCD & 0/52 & 0/79 & 0/74 & 0/0\\
ISC21 & 0/23 & 0/73 & 0/64 & 0/0\\
DINOv2-S & 1/50 & 1/64 & 0/66 & 0/1\\
\bottomrule\end{tabular}\end{table}

Comparing unknown-only and joint operating points exposes the central task boundary (Table~\ref{tab:uonly}). Under unknown-only calibration ($\alpha=1\%$), PDQ, SSCD, ISC21 and DINOv2-S each still recover 105--136/240 registered versions, but they produce 17--88 wrong-sibling errors and accept 147--201/240 withheld siblings as registered versions. This pattern is consistent with transformation invariance helping reject unrelated sprites while reducing discrimination between recolored siblings; the benchmark does not isolate the effect of each model's training objective. Once joint calibration enforces an empirical 1\% selective-error constraint across member and withheld calibration families, PDQ, SSCD and ISC21 abstain on every query (0/240), Color-sensitive falls to 1/240 and DINOv2-S to 2/240, while Original foreground retains 158/240 (65.8\%) with zero wrong versions and zero withheld acceptances.

In the separate source-family task, the ranking reverses: PDQ leads withheld-family recovery at 230/240 (95.8\%), followed by SSCD at 205/240 (85.4\%), Original foreground at 192/240 (80.0\%), DINOv2-S at 180/240 and ISC21 at 160/240. Thus a descriptor's strength on family retrieval does not predict exact-version suitability; under recolored variants, representation invariance transfers directly into version errors.

Table~\ref{tab:strata} disaggregates these plain-descriptor results by source. Exact-version recovery for Original foreground is harder on Kenney real sprites (39/80) than on SD-Turbo (61/80) or Tiny-SD (58/80), showing a source-stratum difference that this experiment does not attribute to a single visual property. On withheld-family recovery, real sprites again lower every descriptor, most sharply for ISC21 (23/80 real versus 73/80 Turbo and 64/80 Tiny). The six native-character test families highlight a distinct edit regime: because pose and equipment changes alter silhouettes more strongly than recolors, Original foreground and PDQ both recover 6/6 registered queries on the family task yet 0/6 withheld poses (only DINOv2-S and Color-sensitive recover 1/6 each). These six characters share one pack and remain descriptive evidence rather than six independent clusters.

At the exploratory stricter target ($\alpha=0.3\%$, 128 pixels, WebP~75, $D=1000$, $K=8$, joint calibration), outcomes are nearly unchanged from $\alpha=1\%$: Original foreground remains 158/240 (0 wrong, 0/410 unknown), Prototype hybrid 152/240 (0 wrong, 0/410), WAM hybrid 153/240 (1 wrong, 0/410), Pixel Seal hybrid 155/240 (0 wrong, 0/410) and TrustMark-Q hybrid 114/240 (0 wrong, 0/410). Because the 410 test unknowns span only five packs, the stricter nominal target does not establish a 0.3\% population error bound.

\subsection{Mechanism: Embedding Drift Versus Message Decoding}
\begin{table*}[!t]\centering
\caption{Paired deployment controls using the Original foreground descriptor across representative regimes ($D=1000$, $K=8$, 240 main test families; Pal.\ = palette). Cells report correct versions with wrong accepted versions in parentheses. The final column adds decoder gains/losses on identical marked pixels under the fixed unknown-only visual cutoff.}\label{tab:controls}
\setlength{\tabcolsep}{3.5pt}\begin{tabular}{@{}llrrrrrr@{}}\toprule
Regime & Cal. & Plain & Drift & Marked idx. & Hybrid, off & Payload only & Hybrid (dec. +/$-$)\\\midrule
Prototype, 128 px, WebP 75 & Unk.-only & 206 (6) & 203 (10) & 203 (14) & 203 (14) & 11 (0) & 203 (14) (+0/$-$0)\\
 & Joint & 158 (0) & 152 (0) & 159 (0) & 159 (0) & 6 (0) & 153 (0) (\NA)\\
\addlinespace[2pt]
Prototype, 128 px, Pal. 8 & Unk.-only & 166 (29) & 153 (26) & 160 (26) & 157 (23) & 82 (0) & 180 (15) (+23/$-$0)\\
 & Joint & 52 (0) & 40 (0) & 46 (1) & 46 (1) & 78 (0) & 73 (0) (\NA)\\
\addlinespace[2pt]
Prototype, 256 px, Pal. 8 & Unk.-only & 175 (29) & 162 (34) & 165 (37) & 164 (37) & 176 (1) & 215 (9) (+51/$-$0)\\
 & Joint & 71 (1) & 54 (0) & 58 (0) & 58 (0) & 169 (0) & 156 (0) (\NA)\\
\addlinespace[2pt]
TrustMark-Q, 128 px, WebP 75 & Unk.-only & 206 (6) & 197 (5) & 201 (15) & 198 (14) & 57 (1) & 199 (14) (+1/$-$0)\\
 & Joint & 158 (0) & 144 (0) & 147 (0) & 147 (0) & 52 (1) & 110 (0) (\NA)\\
\addlinespace[2pt]
TrustMark-Q, 128 px, Crop 5\% & Unk.-only & 166 (15) & 162 (13) & 167 (14) & 163 (12) & 175 (2) & 201 (5) (+38/$-$0)\\
 & Joint & 61 (0) & 59 (0) & 62 (0) & 62 (0) & 169 (0) & 119 (0) (\NA)\\
\addlinespace[2pt]
WAM, 128 px, Crop 5\% & Unk.-only & 166 (15) & 161 (10) & 163 (15) & 159 (13) & 193 (1) & 205 (4) (+46/$-$0)\\
 & Joint & 61 (0) & 62 (0) & 64 (0) & 64 (0) & 185 (0) & 179 (0) (\NA)\\
\addlinespace[2pt]
WAM, 128 px, Atlas & Unk.-only & 164 (14) & 159 (14) & 157 (21) & 155 (21) & 207 (0) & 206 (7) (+51/$-$0)\\
 & Joint & 88 (0) & 82 (0) & 87 (0) & 87 (0) & 205 (0) & 195 (0) (\NA)\\
\addlinespace[2pt]
Pixel Seal, 128 px, Crop 5\% & Unk.-only & 166 (15) & 159 (16) & 172 (14) & 168 (13) & 154 (0) & 204 (5) (+36/$-$0)\\
 & Joint & 61 (0) & 59 (0) & 62 (0) & 62 (0) & 148 (0) & 59 (0) (\NA)\\
\bottomrule\end{tabular}\end{table*}

Table~\ref{tab:controls} separates watermark-induced pixel drift, marked-index re-separation, standalone payload lookup and message reading across representative regimes. Three distinct patterns emerge.

First, in the primary compression regime (128~px, WebP~75), standalone payload lookup largely fails: Prototype recovers 6/240 (joint), WAM 0/240, Pixel Seal 0/240 and TrustMark-Q 52/240 (with 1 wrong family). Marked-index lookup without decoding closely tracks plain matching (147--159/240 joint versus 158/240 plain), whereas TrustMark-Q's joint hybrid falls to 110/240 because its stricter calibrated cutoff discards valid visual matches. Notably, the prototype's fixed-cutoff decoder gain is $+0/{-}0$ at 128~px WebP~75.

Second, under palette reduction (Palette~8), watermarking provides substantial version discrimination. At 128~px, Prototype lifts joint recovery from 52/240 to 73/240 and WAM reaches 77/240; under unknown-only calibration, enabling the Prototype decoder alone adds $+23/{-}0$ correct versions and halves wrong-sibling errors at matched 81.2\% coverage (15 versus 29 wrong at 195/240 accepted; Fig.~\ref{fig:risk}). At 256~px Palette~8, joint recovery more than doubles from 71/240 to 156/240 with Prototype, driven by $+51/{-}0$ decoder gains on identical marked pixels and 169/240 standalone payload recovery.

Third, under geometric resampling (Crop~5\% and Atlas), the WAM and TrustMark-Q hybrids improve on the selected plain descriptor at 128 and 256~px (Fig.~\ref{fig:regimes}). At 128~px, WAM lifts joint recovery from 61/240 to 179/240 on Crop~5\% ($+46/{-}0$ decoder gain; 185/240 standalone payload) and from 88/240 to 195/240 on Atlas ($+51/{-}0$ decoder gain; 205/240 standalone payload). TrustMark-Q similarly rises to 119/240 on Crop~5\% ($+38/{-}0$) and 118/240 on Atlas ($+26/{-}0$). By contrast, Pixel Seal achieves 148/240 standalone payload recovery on 128~px Crop~5\% (0 wrong) and $+36/{-}0$ unknown-only decoder gain, yet its joint hybrid drops to 59/240 showing that successful payload lookup does not necessarily survive the hybrid's visual eligibility and confidence-margin rules. The hybrid requires a payload candidate to pass the foreground-fingerprint gate, which can suppress a correct message after geometric resampling; these counts are consistent with that mechanism but do not isolate it. An OR rule or calibrated score fusion is a future alternative, not an evaluated result here.

Across all 27 resolution-by-export cells per watermark (108 cells total), enabling the decoder at the fixed unknown-only visual cutoff never lost a single correct registered version: Prototype gained $+146/{-}0$ (9 at 64~px, 41 at 128~px, 96 at 256~px), TrustMark-Q $+245/{-}0$ (59, 88, 98), WAM $+272/{-}0$ (13, 123, 136) and Pixel Seal $+164/{-}0$ (8, 68, 88). Conversely, at 64~px, the neural hybrids generally underperform plain matching under lossless and compressed exports (Fig.~\ref{fig:regimes}), falling 14--32 percentage points below plain matching on most non-crop exports; only TrustMark-Q recovers a net gain on 64~px Crop~5\% ($+15$ pp).

\subsection{Scaling, Collisions and Selective-Policy Behavior}
\begin{table*}[!t]\centering
\caption{Effect of sibling count $K$ (at $D=1000$) and archive size $D$ (at $K=8$) on exact-version / withheld-family correct counts (128 pixels, WebP 75, 240 main test families). Archive size has little effect compared with sibling density and calibration mode.}\label{tab:scaling}
\setlength{\tabcolsep}{4pt}\begin{tabular}{@{}lrrrrrrr@{}}\toprule
 & \multicolumn{4}{c}{Siblings $K$ ($D=1000$)} & \multicolumn{3}{c}{Archive distractors $D$ ($K=8$)}\\
\cmidrule(lr){2-5}\cmidrule(l){6-8}
Method & $K=1$ & $K=2$ & $K=4$ & $K=8$ & $D=100$ & $D=1000$ & $D=10000$\\\midrule
Original fg. (u-only) & 234/143 & 219/170 & 212/189 & 206/193 & 206/194 & 206/193 & 206/187\\
Original fg. (joint) & 1/143 & 119/170 & 100/189 & 158/192 & 158/194 & 158/192 & 158/187\\
Prototype hyb. (joint) & 0/125 & 109/158 & 87/181 & 153/186 & 153/192 & 153/186 & 153/175\\
PDQ (joint) & 0/210 & 0/221 & 0/230 & 0/230 & 0/231 & 0/230 & 0/226\\
SSCD (joint) & 3/186 & 0/196 & 0/201 & 0/205 & 0/207 & 0/205 & 0/195\\
DINOv2-S (joint) & 0/144 & 0/168 & 0/175 & 2/180 & 2/185 & 2/180 & 2/149\\
\bottomrule\end{tabular}\end{table*}

\begin{table}[!t]\centering
\caption{Literal pixel-collision stratum at 128 pixels, $D=1000$ and $K=8$ (240 main test families). Cells show correct (wrong). Marking precedes export quantization, allowing decoders to resolve plain-image collisions.}\label{tab:collision}
\setlength{\tabcolsep}{3pt}\begin{tabular}{@{}lrrrr@{}}\toprule
 & \multicolumn{2}{c}{WebP 75} & \multicolumn{2}{c}{Palette 8}\\
\cmidrule(lr){2-3}\cmidrule(l){4-5}
Method & Col. (9) & Non (231) & Col. (8) & Non (232)\\\midrule
Original fg. (u-only) & 0 (3) & 206 (3) & 0 (1) & 166 (28)\\
Prototype hyb. (u-only) & 0 (7) & 203 (7) & 7 (0) & 173 (15)\\
Original fg. (joint) & 0 (0) & 158 (0) & 0 (0) & 52 (0)\\
Prototype hyb. (joint) & 0 (0) & 153 (0) & 4 (0) & 69 (0)\\
WAM hyb. (joint) & 0 (1) & 154 (0) & 5 (0) & 72 (0)\\
\bottomrule\end{tabular}\end{table}

\begin{table*}[!t]\centering
\caption{Selective-marking confirmation results ($D=1000$, $K=8$, 240 main confirmation families, 517 unknown controls). Primary columns report 128 pixels, WebP 75. Random rows give the mean and [min, max] across 20 equal-budget allocations. Secondary columns show 128-pixel Palette 8, pooled 9-edit utility (2,160 queries/role) and WebP 75 utility at 64 and 256 pixels.}\label{tab:selective_full}
\setlength{\tabcolsep}{2.6pt}\begin{tabular}{@{}lrrrrrrrrrr@{}}\toprule
Policy & Marked & Member & Withheld & Utility & $\Delta E_{00}$ & Unk. & Pal.\ 8 & Pooled & 64 px & 256 px\\
 & (/651) & cor. (w.) & acc. & (128) & mean & (/517) & cor. & util. & util. & util.\\\midrule
Never & 0 (0.0\%) & 142 (1) & 4 & +0.244 & 0.000 & 1 & 57 & +0.265 & +0.202 & +0.346\\
Top 20\% & 132 (20.3\%) & 145 (2) & 4 & +0.240 & 0.042 & 2 & 63 & +0.266 & +0.200 & +0.333\\
Random 20\% & 132 (20.3\%) & \NA & \NA & +0.246 [+0.231,+0.271] & 0.060 [0.051,0.067] & 1--2 & \NA & \NA & \NA & \NA\\
Positive gain & 192 (29.5\%) & 145 (1) & 3 & +0.260 & 0.060 & 2 & 68 & +0.273 & +0.202 & +0.294\\
Top 50\% & 327 (50.2\%) & 147 (2) & 3 & +0.254 & 0.127 & 2 & 69 & +0.271 & +0.206 & +0.298\\
Random 50\% & 327 (50.2\%) & \NA & \NA & +0.248 [+0.229,+0.271] & 0.150 [0.143,0.157] & 1--2 & \NA & \NA & \NA & \NA\\
Always & 651 (100.0\%) & 143 (2) & 2 & +0.256 & 0.298 & 2 & 70 & +0.257 & +0.221 & +0.254\\
\bottomrule\end{tabular}\end{table*}

Table~\ref{tab:scaling} shows that unrelated archive size $D$ has far less impact than sibling count $K$. Increasing $D$ a hundredfold from 100 to 10,000 (at $K=8$, 128~px, WebP~75) leaves joint exact-version counts unchanged for Original foreground (158), Prototype hybrid (153) and WAM hybrid (154), and shifts withheld-family counts modestly (e.g., Original 194 to 187, PDQ 231 to 226, DINOv2-S 185 to 149). By contrast, sibling count $K$ sharply changes calibration: under unknown-only rules, Original foreground falls smoothly from 234/240 ($K=1$) to 206/240 ($K=8$) as siblings compete, whereas under joint 1\%-risk calibration it rises from 1/240 ($K=1$) to 158/240 ($K=8$). With only one registered version per family, a withheld sibling strongly resembles the sole enrolled reference, forcing the joint margin rule to abstain broadly; enrolling more siblings improves member-versus-withheld margin separation during calibration. The joint counts nevertheless dip from $K=2$ to $K=4$ (Original foreground: 119 to 100; Prototype: 109 to 87), illustrating finite-sample sensitivity of the calibrated confidence prefix rather than a monotone benefit from adding siblings.

Table~\ref{tab:collision} isolates anchors that become pixel-identical to an enrolled sibling after export. Under 128-px Palette~8 (8 collision anchors), plain matching recovers 0/8 under both operating points, whereas pre-export marking embeds distinguishable signals before quantization: Prototype hybrid resolves 7/8 (0 wrong) under unknown-only calibration and 4/8 (0 wrong) under joint calibration, and WAM hybrid resolves 5/8 (0 wrong, joint). Under 128-px WebP~75 (9 collision anchors), joint recovery is 0/9 for all methods because the surviving watermark signal is insufficient after lossy compression.

Table~\ref{tab:selective_full} details the confirmation selective-marking evaluation. Development fitting (90 rows; intercept $-0.0019$) yielded standardized ridge coefficients of $+0.0207$ for visual collisions, $+0.0066$ for resolution, $-0.0178$ for nearest-sibling distance, $-0.0178$ for RGB entropy, $-0.0123$ for nearest foreign distance and $-0.0001$ for opaque fraction---assigning higher predicted benefit to colliding, closely spaced and flat-palette sprites. On confirmation families at the primary 128-px WebP~75 cell, predicted-gain selection did not surpass random allocations in utility ($-0.006$ at 20\%, $+0.006$ at 50\%, both 95\% CIs spanning zero), and the unconstrained positive-gain policy (192/651 = 29.5\% marked) achieved $+0.260$ utility (versus $+0.244$ never, $+0.256$ always). However, predicted-gain selection incurred strictly lower mean foreground $\Delta E_{00}$ than every one of the 20 random draws at both budgets ($0.042$ versus $[0.051, 0.067]$ at 20\%; $0.127$ versus $[0.143, 0.157]$ at 50\%), because it disproportionately selects sprites where the prototype induces smaller color shifts or leaves pixels unchanged. Secondary columns confirm that export regime and resolution govern whether marking helps at all: at 128-px Palette~8, marking increases confirmation recovery monotonically ($57\to63\to69\to70/240$); pooled across all nine exports at 128~px, positive-gain selection reaches $+0.273$ utility (1,346/2,160 correct members, one wrong member and 32/2,160 withheld-version acceptances) versus $+0.265$ never and $+0.257$ always; yet at 256-px WebP~75, never marking ($+0.346$) substantially outperforms always marking ($+0.254$).

\section{Quality, Cost and Practical Limits}
\begin{table*}[!t]\centering
\caption{Foreground quality medians across all three resolutions on nonempty main test anchors (238 at 64 px, 239 at 128 px, 240 at 256 px). Unchanged counts anchors with zero foreground RGB MSE; PSNR medians cover modified anchors with nonzero MSE. These are metric summaries, not human visibility thresholds.}\label{tab:quality_all}
\setlength{\tabcolsep}{4.5pt}\begin{tabular}{@{}lrrrrrrr@{}}\toprule
Mark & Size (px) & $\Delta E_{00}$ & LPIPS & FLIP & SSIM & PSNR (dB) & Colors ratio (unchanged)\\\midrule
Prototype & 64 & 0.000 & 0.0000 & 0.000 & 1.0000 & 42.7 & 1.00 (121/238)\\
 & 128 & 0.335 & 0.0043 & 0.021 & 0.9928 & 42.5 & 1.03 (31/239)\\
 & 256 & 0.353 & 0.0172 & 0.021 & 0.9854 & 42.9 & 1.09 (6/240)\\
\addlinespace[2pt]
TrustMark-Q & 64 & 0.439 & 0.0005 & 0.028 & 0.9971 & 42.4 & 1.05 (0/238)\\
 & 128 & 0.489 & 0.0021 & 0.040 & 0.9913 & 41.7 & 1.06 (1/239)\\
 & 256 & 0.662 & 0.0064 & 0.053 & 0.9800 & 39.9 & 1.18 (0/240)\\
\addlinespace[2pt]
WAM & 64 & 1.647 & 0.0002 & 0.034 & 0.9971 & 40.9 & 1.10 (0/238)\\
 & 128 & 2.080 & 0.0011 & 0.048 & 0.9897 & 38.4 & 1.18 (0/239)\\
 & 256 & 2.814 & 0.0044 & 0.067 & 0.9765 & 36.8 & 1.32 (0/240)\\
\addlinespace[2pt]
Pixel Seal & 64 & 0.181 & 0.0001 & 0.022 & 0.9996 & 49.3 & 1.01 (0/238)\\
 & 128 & 0.240 & 0.0004 & 0.024 & 0.9986 & 47.2 & 1.01 (0/239)\\
 & 256 & 0.368 & 0.0038 & 0.029 & 0.9956 & 43.8 & 1.06 (0/240)\\
\bottomrule\end{tabular}\end{table*}

\begin{table}[!t]\centering
\caption{Development-only decoder check (30 anchors): mean bit accuracy (\%) and finite outputs for full RGB versus the alpha-preserving RGBA adapter. Both transparency handling and lossy compression at 128 pixels reduce decoding.}\label{tab:adapter_ext}
\setlength{\tabcolsep}{3pt}\begin{tabular}{@{}llrr@{}}\toprule
Mark & Condition & Full RGB & RGBA adapter\\\midrule
TrustMark-Q & 128 px, PNG & 100.0; 30/30 & 82.5; 30/30\\
 & 128 px, WebP 75 & 68.8; 30/30 & 63.7; 30/30\\
 & 256 px, WebP 75 & 92.0; 30/30 & 76.1; 30/30\\
\addlinespace[2pt]
WAM & 128 px, PNG & 100.0; 30/30 & 97.3; 28/30\\
 & 128 px, WebP 75 & 56.4; 21/30 & 52.8; 18/30\\
 & 256 px, WebP 75 & 71.8; 28/30 & 72.3; 24/30\\
\addlinespace[2pt]
Pixel Seal & 128 px, PNG & 95.3; 30/30 & 69.7; 30/30\\
 & 128 px, WebP 75 & 50.0; 30/30 & 50.4; 30/30\\
 & 256 px, WebP 75 & 63.5; 30/30 & 53.7; 30/30\\
\bottomrule\end{tabular}\end{table}

\begin{table*}[!t]\centering
\caption{Warm component timings at 128 pixels on 30 development anchors, after five warm-up calls, with batch size one. Values are median / 95th percentile milliseconds on the same Apple M1 host (8 GB unified memory). Bytes describe canonical vectors or expected codewords, excluding identifiers, search structures, images and model weights.}\label{tab:runtime}
\setlength{\tabcolsep}{5pt}\begin{tabular}{@{}llrrr@{}}\toprule
Method & Device & Embed (ms) & Extract / decode (ms) & Bytes per entry\\\midrule
Original foreground & CPU & \NA & 0.50 / 0.69 & 520\\
Color-sensitive & CPU & \NA & 0.73 / 0.91 & 960\\
PDQ & CPU & \NA & 0.48 / 0.50 & 32\\
SSCD & MPS & \NA & 32.69 / 34.99 & 2048\\
ISC21 & MPS & \NA & 140.74 / 145.54 & 1024\\
DINOv2-S & MPS & \NA & 21.37 / 26.03 & 1536\\
Prototype & CPU & 18.78 / 59.05 & 1.20 / 2.20 & 8\\
TrustMark-Q & MPS & 26.41 / 27.55 & 32.36 / 34.66 & 13\\
WAM & MPS & 66.38 / 67.85 & 116.00 / 120.04 & 4\\
Pixel Seal & MPS & 119.15 / 122.15 & 55.89 / 56.97 & 32\\
\bottomrule\end{tabular}\end{table*}

Table~\ref{tab:quality_all} summarizes foreground-centered distortion metrics across all three resolutions on nonempty main test anchors. Metric rankings diverge across watermarks: Pixel Seal causes the smallest median color change ($\Delta E_{00}=0.240$ at 128~px), highest PSNR (47.2~dB), lowest LPIPS (0.0004) and minimal palette growth (1.01$\times$), whereas WAM produces the largest $\Delta E_{00}$ (2.080 at 128~px, 2.814 at 256~px) and palette expansion (1.18$\times$ and 1.32$\times$) despite moderate LPIPS (0.0011 at 128~px). At 64~px, the foreground prototype leaves 121/238 anchors completely unchanged (zero foreground RGB MSE), explaining its zero median $\Delta E_{00}$, LPIPS and FLIP; its 42.7~dB PSNR median reflects the modified subset. Eight-color separability diagnostics at 128~px identify 8/240 main test anchors pixel-identical to an exported registered sibling, of which 2 are new collisions relative to PNG.

Table~\ref{tab:adapter_ext} separates transparency-adaptation loss from compression loss on 30 development anchors. Preserving alpha lowers PNG bit accuracy at 128~px from 100.0\% to 82.5\% (TrustMark-Q), 100.0\% to 97.3\% with two non-finite masks (WAM), and 95.3\% to 69.7\% (Pixel Seal). Under 128-px WebP~75, however, decoding degrades sharply even in full RGB (TrustMark-Q 68.8\%, WAM 56.4\% with 21/30 finite, Pixel Seal 50.0\%). WAM's RGBA adapter returns only 18/30 finite outputs there, versus 21/30 for full RGB. This shows that both small-resolution compression and the alpha-preserving wrapper can limit recovery. At 256-px WebP~75, full-RGB TrustMark-Q recovers 92.0\% versus 76.1\% for RGBA, highlighting the interaction between resolution and transparency.

Table~\ref{tab:runtime} reports warm batch-one component timings and canonical entry sizes on the Apple M1 host (8~GB unified memory). CPU descriptors extract in under 1~ms (Original foreground: 0.50~ms median, 520~B; PDQ: 0.48~ms, 32~B), whereas neural descriptors require 21--141~ms on MPS and 1,024--2,048~B per reference. Searching all 15,208 references with Original foreground on CPU takes a median 3.22~ms per query (95th percentile 3.24~ms). Encoding takes 18.78~ms for Prototype (CPU), 26.41~ms for TrustMark-Q, 66.38~ms for WAM and 119.15~ms for Pixel Seal (MPS). Computing the selective policy's six enrollment features across all 651 families and three sizes took 2.59~s in one CPU pass (excluding descriptor extraction), with 0.032~ms median regression scoring and 0.344~ms for top-20\% selection at 128~px (93,744~B float64 feature matrix; 152~B parameters). Initialization and disk I/O are excluded; component percentiles cannot be summed into pipeline percentiles.

Foreground PSNR and CIEDE2000 describe pixel changes. We also average spatial SSIM, LPIPS~\cite{lpips} and LDR-FLIP~\cite{flip} maps over source pixels with alpha at least 240 after neutral-gray compositing. Their receptive fields can include neighboring background. Resizing can remove the remaining qualifying pixels from a small sprite; such queries remain in identification denominators, while their foreground quality is undefined. These masked summaries and unique-color inflation are diagnostics, not evidence of human imperceptibility. Nonzero minimum RGB distance between siblings does not establish that players can see the distinction.

The evaluation covers ordinary export operations and a finite registered collection. It does not study adversarial forgery, cryptographic security, ownership adjudication or distribution shifts beyond the selected sources. The real assets share a common creator and pack organization. Constructed hue/brightness variants dominate the main version hierarchy, two generators cover a limited style range, and only 21 native-character groups provide additional pose/equipment evidence. These limits constrain claims about arbitrary game-art pipelines.

The uniform codeword adapter and alpha-preserving watermark wrapper make the comparison explicit but differ from complete upstream systems. Similarly, released fingerprint embeddings with the stated distance functions are not every possible tuned copy-detection pipeline. The mixed archive and reserved-codeword design define the reported gallery-size effects. A fully marked archive, a registry that omits never-emitted identifiers, or different visual eligibility rules may produce different results.

\section{Conclusion}
The benchmark exposes a practical separation between family retrieval and registered-version identification. At 128-pixel WebP~75, PDQ and self-supervised copy detection (SSCD) recover 230/240 and 205/240 withheld families, respectively, yet both return 0/240 correct versions under the joint empirical 1\%-risk rule; the foreground descriptor retains 158/240 correct versions. Export conditions change the value of marking: at 128-pixel Palette~8, the Prototype hybrid resolves four of eight literal sibling collisions under joint calibration versus zero for plain matching, while WAM increases correct versions from 61 to 179 under crop and from 88 to 195 under atlas resampling. Across the 108 tested watermark-by-size-by-export cells, enabling the decoder at a fixed visual cutoff gains correct answers without losing one, although each complete system has its own calibration and visual cost.

These gains do not extend to the predeclared primary WebP~75 contrast: the development-selected Prototype hybrid recovers 153/240 versus 158/240 for the foreground fingerprint ($-2.1$ percentage points; paired 95\% interval $-7.9$ to $+3.3$), failing the five-point practical-gain criterion. On separate confirmation families, selected marking does not beat equal-budget random marking in primary utility, though it produces lower measured mean foreground color change in all 20 random comparisons at each budget. Asset registries should choose the identity level and export path first, then weigh marking's measured retrieval benefit against its pixel and enrollment costs. The empirical calibration and finite source packs do not establish a population error guarantee.

\appendices
\section{Foreground Prototype Watermark Specification}\label{app:prototype}
The benchmark's development-selected prototype is \texttt{strategai-fg-dct-bch32-v1}. Let $A\in\{0,\ldots,255\}^{H\times W\times4}$ be the RGBA image and $M(y,x)=[A(y,x,3)\geq240]$. Count $N_{\rm fg}=\sum M$ and take the tight foreground bounding box with exclusive upper bounds. Beginning at its upper-left corner, scan nonoverlapping $8\times8$ blocks in row-major order. Keep a block when at least 58 of its 64 pixels satisfy $M=1$ (occupancy at least 0.9). Let the ordered eligible blocks be $\mathcal B$. Embedding returns the original image, and extraction abstains, if $N_{\rm fg}<1024$ or $4|\mathcal B|<63$. The latter condition requires at least 16 blocks.

For identifier $z$, the benchmark fixes seed zero. It hashes the RFC~8785 canonical JSON serialization of $[z,0]$ with SHA-256 and takes the first four bytes, most-significant-bit first, as a 32-bit payload $u$~\cite{rfc8785}. The implemented \texttt{bchlib.BCH(5,m=6)} supplies 27 parity bits $p$; the 63-bit transport vector is $c=u\,\|\,p\,\|\,0000$. This is a shortened $\mathrm{BCH}(59,32,t=5)$ representation with four transport pad bits, not a primitive $(63,32)$ code.

For each eligible block $j$, compute BT.601 luminance $Y=0.299R+0.587G+0.114B$ and its orthonormal two-dimensional DCT $C$. The four ordered coefficient pairs are $((1,2),(2,1))$, $((1,3),(3,1))$, $((2,3),(3,2))$, and $((1,4),(4,1))$. Pair $k$ carries bit $c_{(4j+k)\bmod63}$. With $s=2c_{(4j+k)\bmod63}-1$ and gap $g=C[a_k]-C[b_k]$, update the pair only if $sg<8$: add $(8s-g)/2$ to $C[a_k]$ and subtract it from $C[b_k]$. The residual is the inverse-DCT luminance change. Add it equally to RGB, testing multipliers $1,.75,.5,.25,.125,.0625,0$ in order after rounding and clipping to 8-bit RGB. Restore original RGB where alpha is below 240 and keep alpha unchanged. Use the first multiplier whose maximum block CIEDE2000 difference from the original RGB is at most 2.5; multiplier zero always permits a block to remain unchanged.

Extraction repeats the mask and block selection. For each pair, it adds the sign of the observed DCT gap to vote accumulator $V_{(4j+k)\bmod63}$ and returns bit $\hat c_m=[V_m>0]$. The standalone API can BCH-correct the first 59 bits and return the 32-bit payload hash, or abstain on decoding failure. This benchmark instead compares the hard 63-bit $\hat c$ directly with each registered expected word using fractional Hamming distance. An invalid extraction abstains. Lookup rejects nearest-codeword ties within $10^{-6}$ and applies the unknown-calibrated distance cutoff; a hybrid payload answer must also pass its fingerprint distance gate. Thus the reported prototype result evaluates this common registry lookup, not the standalone BCH API.

\subsection{Fingerprint Control Descriptors}\label{app:descriptors}
The Original foreground descriptor uses the tight box of pixels with alpha at least 240, composited on RGB gray 128 using the recorded alpha. It resizes the crop to $32\times32$ and $64\times64$ with Lanczos, converts each to grayscale, takes orthonormal DCTs, divides each low-frequency $8\times8$ array by its resize dimension, and averages the arrays. Its 64 hash bits test each averaged coefficient against the median of the other 63 coefficients. For its 128-dimensional color vector, an $8\times8$ box-filtered composite supplies 64 BT.601 luminances, 32 horizontally paired red means, and 32 horizontally paired blue means, all scaled to $[0,1]$. The color-sensitive control instead resizes the full gray-composited image to $8\times8$ by box filtering and concatenates its 192 RGB values (scaled by $1/(255\sqrt{192})$) with 16-bin histograms of each HSV channel over original pixels with nonzero alpha. Each histogram is divided by its foreground sample count and by $\sqrt{3}$; Euclidean distance ranks the resulting 240-dimensional vectors. Images without qualifying support abstain.

\section*{Data and Reproducibility}
The source and numerical replay packages accompanying this manuscript include the study implementation and saved per-query decisions. The project repository is \url{https://github.com/a-bhimava/digital-watermarking-vs-image-fingerprinting-for-game-asset-identification}. The replay checks 5,112 aggregate files (8,281,440 rows), 233,280 matched-coverage rows, and the reported intervals and tables without running neural models. Full verification checked 404,877,600 decision entries and reconstructed policy fitting from development labels.

Within the source package, collection and analysis locks, generation recipes, model digests and upstream terms are recorded in \path{reports/identification/inventory.json}, \path{docs/identification/SOURCES.md}, and \path{docs/identification/REPRODUCTION.md}. Model revisions are SD-Turbo \texttt{b261bac6\allowbreak fd2cf515\allowbreak 557d5d07\allowbreak 07481eaf\allowbreak a0485ec2} and Tiny-SD \texttt{cad0bd74\allowbreak 95fa6c4b\allowbreak cca01b19\allowbreak a723dc91\allowbreak 627fe84f}; PDQ uses \texttt{pdqhash} v0.2.10. The selected Kenney assets come from the recorded \texttt{shorepine/kenney} mirror at commit \texttt{3694c687\allowbreak 9e487c10\allowbreak 8f55677b\allowbreak e7dd2ca7\allowbreak 5b07cc3b}; Kenney's own license statement and per-image hashes are recorded separately. Vendor revisions and weights have SHA-256 inventory records. Re-running generation or extraction requires those upstream artifacts and their terms.
\IEEEtriggeratref{22}
\bibliographystyle{IEEEtran}
\bibliography{references}
\end{document}